PREPRINT

# When Does Reading Count as Review?
## AI Explanations, Revision Rights and the Fate of Objections

**Zhongjie Zheng[1], Luoqi Wang[2], Yuhan Chen[2] and Jiaqun Zheng[3]**

[1] Department of Internet of Things Engineering, College of Mathematics and Computer Science
[2] College of Mathematics and Computer Science [3] School of Marxism
Guangdong Ocean University, Zhanjiang, China
Correspondence to Jiaqun Zheng at 619113990@qq.com

## Abstract

A reviewer spots an unsupported claim in an AI-assisted report, cites the evidence and supplies a correction. Why might the organisation still publish the error? We trace who identifies the error, who records and resolves the objection, and who bears the cost if the claim is released. The framework distinguishes the power to change the draft awaiting approval from the power to sign it. We propose a factorial experiment that varies how an AI explanation is presented and which draft is preselected, while holding the objection and permissions fixed. Suppose checking is optional, approvers bear rework costs and others bear the cost of errors. With the original draft pending, we predict that numbered steps increase erroneous release relative to matched prose. The effect should disappear or reverse when the correction is pending. We derive the same pattern from a simple model of default acceptance in which verification behaviour never changes. To distinguish these accounts, we specify additional conditions without a preselected draft, link personal verification reports to source records and test editing rights in a separate reviewer-approver study. We report theoretical predictions and illustrative calculations. The experiments have yet to be conducted.

## 1. Introduction

An AI-assisted report concludes that tutoring raised exam scores. Two research assistants independently find the same problem. Students chose whether to enrol, and those who enrolled already scored higher at entry. Both assistants cite the entry records and propose the same correction, “Students who received tutoring scored higher on the final exam.” One assistant can only attach a comment. The other can put the revised sentence into the draft awaiting approval. If the same supervisor signs the pending version in each case, one report makes an unsupported causal claim and the other reports an observed difference.

How much does the form of the AI explanation matter once someone has already challenged its conclusion? Research on chain-of-thought (CoT) faithfulness asks whether the displayed steps reflect model computation (Kudo et al., 2026; Turpin et al., 2023). Studies of reliance examine when people accept bad advice (Buçinca et al., 2021; Jacobs et al., 2021), while work on learning asks which skills persist when assistance ends (Bastani et al., 2025; Kestin et al., 2025). Our question concerns the interval between a documented objection and a signature.

We call it *objecting without amending* when a reviewer records a warranted objection and the disputed error survives release. The reviewer may have exercised excellent judgment. What matters next is who can change the text before sign-off, who can block it and who will pay for a mistake. We use the term *objection chain* for the sequence that links those decisions.

Work on transparency distinguishes access from intelligibility (Burrell, 2016) and visibility from the power to contest a decision (Ananny and Crawford, 2018). Similar concerns arise in research on scientific understanding (Messeri and Crockett, 2024), expertise, creativity and public legitimacy (Alvarado, 2026; Davis and Sloane, 2026; Kwan and Hung, 2026; Sharlamanov, 2026). Fan et al. (2026) describe how having an explanation at hand can create a sense of knowing. Fernandes et al. (2026) compare reported reliance with prompt logs. Richardson et al. (2026) examine records of objections and revisions. We connect these lines of work by asking which version of a challenged claim enters the organisational record.

We make three contributions. First, we define four outcomes that distinguish a corrected report, a released error, a blocked report and an unresolved objection. Second, we show algebraically why the predicted interaction between explanation format and the pending draft cannot by itself identify a failure to check evidence. Third, we specify separate tests of default acceptance, personal verification and editing authority. The tutoring example illustrates how to code decisions, and three public cases show why a later remedy must be distinguished from the original decision.

This is a theoretical analysis. We use studies located through targeted searches of Web of Science, Google Scholar and arXiv (last searched 26 December 2026), supplemented by backward citation tracing. The searches covered CoT faithfulness, reliance on explainable AI, cognitive offloading, organisational voice and AI-assisted skill formation. The selection is purposive. We use these studies to assess the assumptions behind the proposed tests. We report no new participant data.

# 2. Four levels of analysis

## 2.1 Transparency, visibility and the redistribution of epistemic authority

Separating analytical levels builds on critical data studies showing that algorithmic visibility does not automatically confer intelligibility, contestatory power or sound collective understanding (Ananny and Crawford, 2018; Burrell, 2016; Messeri and Crockett, 2024).

A reader may take a fluent sequence of steps as evidence that someone has checked the underlying records. We call this possibility the *visibility illusion*. We reserve *redistribution of epistemic authority* for a durable change in who can revise a claim, approve it, prevent release or bear the costs of error. The first concerns an inference by a reader. Establishing the second requires evidence about rules and decisions across cases.

Organisational theory describes how formal authority, limited time and the conditions for speaking up shape decisions (Detert and Burris, 2007; Edmondson, 1999; March and Simon, 1958; Weber, 1978; Yeung, 2018). Work on the division of cognitive labour asks who frames problems, revises standards and bears the costs of mistakes (Hu, 2026; Zhang and Dai, 2026). As in situated learning (Lave and Wenger, 1991), the opportunities a person has to participate matter. We ask how the form of an AI explanation affects what happens within these arrangements.

## 2.2 Four analytical levels and their evidential boundaries

Debates about CoT routinely conflate four questions concerning computation, warrant, responsibility and learning. Table 1 distinguishes them and matches each to its appropriate evidence.

**Table 1.** Four analytical levels and their evidential boundaries

| Level | Question | Appropriate evidence | What it cannot establish |
| --- | --- | --- | --- |
| **1. Computational faithfulness** | Do displayed steps causally participate in producing the answer? | Intervention on intermediate steps, causal probes, execution records | Whether the stated reasons are good reasons; whether a user should accept them |
| **2. Evidential support** | Does the displayed argument warrant its conclusion? | Independent recomputation, source checking, examination of premises and inferences | Whether any agent is accountable for the commitment |
| **3. Normative answerability** | Who can answer for, bear the consequences of and revise a commitment? | Theories of agency; institutional and legal allocation of responsibility | Whether the text is causally faithful |
| **4. Methodological formation** | What capacities change in the user after the interaction? | Pre-tests, delayed post-tests, transfer tasks with the tool removed | Whether a single output was correct |

A model’s internal computation, the steps shown to a user and an explanation generated after the answer may differ. Studies that intervene on intermediate reasoning (Kudo et al., 2026; Turpin et al., 2023) address a different question from studies of how users read the resulting text. Even a faithful trace can start from a false premise. Likewise, evidence that learners benefit from explaining a problem to themselves (Chi et al., 1989) cannot establish how a model generated an answer.

We use *direct acceptance* for treating a displayed rationale as sufficient grounds for a decision without independently weighing the evidence (Yan, 2026). A person may instead delegate a check deliberately or become dependent on assistance over time (Hou and Jiang, 2026; Risko and Gilbert, 2016). We use *methodological formation* for the ability to frame a problem, specify what evidence would answer it, revise a judgment for reasons and apply the same principle unaided in another setting.

Morreale et al. (2026) warn that a coherent narrative may distract readers from questions of accountability. A displayed explanation can also help them test a premise against a record or a tool log. The distinction matters when a supervisor takes a numbered explanation to mean that a colleague has already checked the evidence.

## 3. Revision rights and the decision to release

### 3.1 Which effects might be specific to AI?

A colleague’s report could produce the same divergence as the tutoring example. Formal authority predates the interface (March and Simon, 1958; Weber, 1978), and access to information can confer influence beyond formal decision rights (Aghion and Tirole, 1997). Whether an employee’s suggestion is implemented depends in part on the recipient’s position and competence (Burris et al., 2023). In a 31-month ethnography, Satterstrom et al. (2021) traced 49 of 208 initially rejected ideas through to implementation. Richardson et al. (2026) examine whether challenges recorded in reviews change how authors frame their claims. Research on contestable AI and oversight likewise identifies the importance of time, access to evidence, authority and the costs of reversal (Alfrink et al., 2023; Ibitoye et al., 2026; Paul, 2026).

We ask whether the effect of explanation format on release depends on which draft is pending, and whether it differs for a human-authored rationale. Three features of AI interfaces motivate the comparison.

**1. Authorship.** A reader can see a complete sequence of steps yet have no identifiable analyst to ask why a source was omitted.

**2. Control over presentation.** A platform designer can change the numbering, detail and order of explanations across many workplaces without changing any reviewer’s permissions.

**3. Signals of prior review.** An interface can display a completed sequence even when the objection register shows an open dispute. An approver may infer that the sequence includes an independent check.

A companion comparison would use human-authored rationales matched on content, length, format, source access and checking time. A separate answer-only condition would provide a baseline. Similar format-by-default interactions across sources would support a general effect of presentation. A difference between sources would motivate a further test using identical text with independently varied source labels to distinguish attribution from differences in wording.

The design must specify revision rights, the time and cost of checking, what the interface displays and who can verify the task or bear losses. Confidence labels, narratives and inspectable tool logs support different kinds of scrutiny (Woodruff and Hewitt, 2026). A prompt to reconsider a decision (K Xu et al., 2026) can help only if the workflow allows time to act. Leadership, psychological safety and avenues for appeal also shape what happens after a concern is raised (Detert and Burris, 2007; Edmondson, 1999; Hirschman, 1970; Yeung, 2018).

### 3.2 Four authority capacities and four objection outcomes

Four features of the workflow can vary independently. *Revision rights* let someone change a coding rule or a claim in the working draft. *Sign-off authority* determines who can commit the organisation to a version. An *effective veto* lets someone prevent release. *Error-cost allocation* determines who must repeat the work, face sanctions or bear reputational damage. A supervisor may sign a report while a reviewer controls its wording and a third party absorbs the losses.

Two independent assessors use a prespecified rubric to determine whether an objection identifies an unsupported claim, locates the relevant evidence and supplies a replacement that repairs the defect. They record their judgments separately and resolve disagreements before randomisation. Clarification requests remain outside the set of warranted objections. For each eligible objection we record the first release or explicit blocking decision within a fixed window. An objection still awaiting a decision at the deadline receives code R4 (Table 2).

**Table 2.** Outcomes of a warranted objection at the observation deadline

| Outcome | Definition | Coding rule |
| --- | --- | --- |
| **R1 Substantive correction** | The released version resolves the documented error through a change to the wording, analysis or coding rule. | Blind version comparison against the fixed objection register; pathway outcome read jointly with R2/R3 (O1) |
| **R2 Erroneous release** | The error survives into a signed-off report despite registration | The released claim still contains the error, even if the author changed its wording or acknowledged the objection. |
| **R3 Effective block** | Release of the erroneous report is prevented on the basis of the objection | An explicit decision withholds or withdraws the report before release because of the objection. |
| **R4 Pending / unadjudicated** | No decision is recorded within the observation window | Record the unresolved status separately. Distinguish a known pending decision from a missing record. |

Erroneous release (R2) is the primary failure measure for P1a. We report correction (R1), blocking (R3) and pending status (R4) alongside it. A fall in corrections may reflect more effective blocks. Conversely, an increase in blocks cannot cancel out an increase in released errors. We therefore report the four shares separately, together with indicators of acknowledgement and responsibility (Appendix A.3).

The effect of granting editing rights (P1b) is an empirical question. A reviewer under time pressure may leave those rights unused. Conversely, a responsive supervisor may accept every justified correction from a reviewer who can only comment (Detert and Burris, 2007). We predict that editing rights increase R1 on average when the quality of objections and the available checking time are held constant.

### 3.3 Why stepwise form can matter after an objection is registered

Suppose an approver sees the original analysis, a registered objection, a link to the relevant evidence and replacement wording. Both drafts are visible, with one marked as pending. Only the approver sees the assigned explanation format. Four processes may affect the decision.

1. **Apparent completion.** A numbered sequence ending in a conclusion may lead the approver to infer that someone has already checked each step. The objection then looks like a late comment on a finished review. This extends the explanation-as-known heuristic of Fan et al. (2026) to a decision involving several people.

2. **Expected rework.** Reopening the analysis may appear to require repeating every listed step. An approver rewarded for throughput may overestimate the cost of checking a single disputed inference.

3. **Responsibility.** The sequence gives the approver a ready account of the procedure followed. That account may make signing easier to defend, particularly when someone else bears the cost of an error.

4. **Locating the error.** Numbering can also help a reader find the faulty inference. If checking is quick or the approver bears the cost of failure, this advantage may outweigh the other three processes.

The pending draft determines which decision requires reopening the text. When the flawed version is pending, adopting the correction requires a change. When the correction is pending, restoring the disputed claim requires a change. If numbered steps simply increase trust in the original analysis, the risk of erroneous release should instead rise under both defaults.

Hesselmann (2024) describes editors who could identify problems with plagiarism screening but had few ways to act on those criticisms. Detailed similarity reports could also help them investigate. The tutoring example shows how a reviewer can exercise influence without a signature. By putting a correction into the pending draft, the reviewer changes which claim the supervisor must actively reinstate. A record of who signed the report would miss this transfer of influence.

We expect the first three processes to dominate when verification is optional, approvers bear rework costs and downstream users bear error costs. Charging approvers for mistakes or allowing one-click recomputation should narrow the format difference under the original default. Requiring approvers to identify the faulty inference could reverse it. A separate sentence-selection task with matched boundaries and balanced target positions can test whether numbering helps readers locate the error without making checking compulsory in the sign-off task.

## 3.4 Testing explanation format and the pending draft

Independent readers inspect the same records and propose corrections. After assessment, we remove step numbers, reviewer identities and group cues from the objection register. Each approver in a new sample receives one case with the same registered objection, evidence locator and replacement. We independently randomise the format of the AI analysis and the draft marked as pending (Table 3). The two formats use the same sentences in the same order. Only step numbers and paragraph breaks vary. The explanation always accompanies the original analysis, even when the corrected draft is pending.

Both versions appear side by side in counterbalanced positions. Approvers can sign either version or block release. Each decision requires one explicit action, and time spent consulting sources counts against a fixed review period. Simulated error costs fall on downstream users. Expiry without a decision leaves the case pending. The same person holds final sign-off authority under all four arrangements.

**Table 3.** Randomised conditions with the same objection and sign-off options

| Explanation format | Original draft pending | Corrected draft pending |
| --- | --- | --- |
| **Continuous prose** | **Cell A** Original draft preselected | **Cell B** Corrected draft preselected |
| **Stepwise explanation** | **Cell C** Original draft preselected | **Cell D** Corrected draft preselected |

We predict that numbered steps increase erroneous release when the original is pending (C versus A), without a corresponding rise in blocking. When the correction is pending (D versus B), the increase should disappear or reverse. A positive interaction alone would leave open both the direction of the two effects and their cause.

### Why the interaction cannot identify the mechanism

Consider a simple counterexample. With probability $q$ an approver signs the preselected draft. Otherwise the approver uses a rule that releases the erroneous claim with probability $r$ regardless of format or default. The rule may also yield a correction, a block or a pending case. Let $q_{\mathrm{S}}$ and $q_{\mathrm{P}}$ be the probabilities of following the default under stepwise presentation and prose, respectively. Assume that the source checks take place before this choice and are identical across conditions. Only the probability of accepting the default changes.

If the original is pending, the error risk is $q + (1 - q)r$. If the correction is pending, the risk is $(1 - q)r$. Writing $p_A$ through $p_D$ for the risks in Table 3 and $\Delta q = q_S - q_P$, subtraction gives

$$p_C - p_A = (1 - r)\Delta q \qquad \text{and} \qquad p_D - p_B = -r\Delta q.$$

The difference between these effects equals $\Delta q$. For example, let $r = 0.20$ and let default acceptance rise from 0.25 to 0.45. Erroneous release rises from 40% to 56% when the original is pending and falls from 15% to 11% when the correction is pending. The interaction is 20 percentage points, even though nobody changes how they check evidence. These are hypothetical probabilities.

In two additional arms, neither draft is preselected. The model then predicts a risk of $r$ for both formats. A persistent format difference would contradict this restricted account. Lower source inspection together with more erroneous releases would support the proposed checking mechanism, although other explanations would remain possible. Appendix A.1 specifies the contrasts and a separate test of editing rights.

### 3.5 Tracing a decision beyond sign-off

The objection chain has four stages. A reviewer detects a flaw, registers it with evidence, and puts it before someone who can adjudicate it. If the report is released, a further question arises about who bears the consequences. The experiment begins with a registered objection, so it cannot estimate how often reviewers fail to spot or report a flaw. The public records in Table 4 illustrate why the timing of a challenge and the authority to act on it matter.

**Table 4.** Three public cases illustrating the timing of objections, decisions and remedies

| Case and source | Reported objection | Who could act | Review process | Consequences and remedies |
|---|---|---|---|---|
| **C1 *Matter of Newby v. Adelphi Univ.*, 2026 NY Slip Op 26021 (Nassau Cty. Sup. Ct., 28 Jan 2026)** | Turnitin gave a “100%” AI score; student objected in writing the same day, citing two detectors at 0% | Academic integrity officer both determined the violation and heard the appeal | The court found that the officer “failed to even consider” the defence | The student received a zero and faced sanctions. The court annulled the finding, ordered expungement and rescinded the sanctions. |
| **C2 DEWR / Deloitte, *Targeted Compliance Framework* review (Australian Parliament, 2025; Deloitte, 2025a, 2025b, 2025c)** | On 22 August 2025 DEWR relayed an external challenge to the case citations and footnotes in the Amato summary (p. 58). | Commissioning department demanded verification and a published statement of corrections | DEWR linked the errors to possible effects of using generative AI in case summarisation and citation formatting. | Deloitte amended the summary after publication and said the findings and recommendations were unchanged. |
| **C3 Nationwide (Austin), KUT News, 13 May 2025 (McGlinchy, 2025)** | Insurer threatened non-renewal over an aerial “poor roof” rating; homeowner stated the roof was one year old | State regulator’s inquiry prompted review; homeowner had already found another insurer | Evidence-access asymmetry and delayed external escalation; internal review of the wrong aerial report | Nationwide acknowledged that it had reviewed the wrong aerial report. The homeowner owed the lender US$156 for a gap in coverage. |

We assign no R1–R4 codes to these cases. The court in C1 addressed the handling of a defence and left the accuracy of the detector unsettled. The contractor in C2 corrected a published report. In C3 the insurer acknowledged its mistake after the homeowner had incurred a charge. None of the records supplies the controlled comparison in Table 3. Section 6.2 uses a hypothetical review to illustrate the coding rules.

### 3.6 Who can act and who bears the costs?

An organisation can document participation while giving reviewers little influence over the signed text. Following a claim across versions connects research on individual judgment (Fan et al., 2026) with studies of review records and the implementation of suggestions (Richardson et al., 2026; Satterstrom et al., 2021). Table 5 sets out practical responsibilities for the people who use, design and govern such systems.

**Table 5.** Allocation of authority and accountability across actors

| Actor | Formal revision rights | Substantive correction | Effective veto | Error-cost bearing |
| --- | --- | --- | --- | --- |
| **Users** | Request raw records; revise the frame in formative or value-laden work | Record the objection and locate the supporting evidence. | Withhold approval when an unresolved defect warrants a block. | Bear consequences where granted authority; avoid shifting latent errors downstream |
| **Designers** | Separate internal reasoning, user-facing summaries and tool logs | Provide objection and versioning channels preserving the review trail | Provide a way to pause release or require an independent answer (Buçinca et al., 2021). | Disclose visibility and logging limits so deployers can allocate responsibility |
| **Deploying institutions** | Specify where rationale display is appropriate or prohibited; assign rule-revision authority | Record substantive correction and report revision; evaluate unaided transfer | Define who may block release and under what evidence | Assign accountability for wrong recommendations and correction costs |
| **Professional communities** | Maintain evidence-appraisal standards for AI-assisted work | Require documentation of how objections were resolved | Check whether formal veto aligns with epistemic warrant | Preserve accountability for commitments signed under one’s name |

For a routine, reproducible calculation, access to the input and a way to rerun it may be sufficient. Where a judgment turns on a contested assumption, the record should also show who could change the assumption and who could stop release.

## 4. When reading feels like verification

### 4.1 Checking, confidence and later learning

The visibility illusion makes two separable predictions. A reader who sees fluent steps may check fewer claims. A reader may also say they personally verified a claim when they did not. Someone who correctly reports relying on a colleague could exhibit the first behaviour without the second. A further question is whether repeated assistance displaces practice and weakens later unaided performance. Testing that link requires repeated checking logs and a control group with equal practice.

Any test must identify the display, the audience, the task and the comparison condition. For example, XO Xu et al. (2026) found that multimodal explanations increased automation bias among lay users but not clinicians in a study of 623 lay participants and 153 primary care physicians. A result for that interface may not extend to a text summary or a tool log. An answer-only comparison also changes the amount of information, whereas matched prose holds the wording fixed.

### 4.2 Competing explanations

Several accounts predict that readers will defer to an AI explanation. Table 6 compares seven alternatives with the visibility illusion and identifies which observations might distinguish them.

**Table 6.** Competing explanations of the proposed effect

| Explanation | Core claim | Representative evidence | How it differs from the visibility illusion |
| --- | --- | --- | --- |
| **Illusion of explanatory depth** | People overestimate understanding of causal mechanisms | Rozenblit and Keil (2002) | Focuses on self-rated understanding rather than AI interfaces or organisational outcomes |
| **Pre-emption by epistemic authority** | A trusted authority replaces independent weighing of evidence | Zagzebski (2012); Lack et al. (2026) | Driver is perceived authority rather than stepwise textual form |
| **Cognitive forcing and overreliance** | Explanations alone do not reduce overreliance; forcing analysis does, at a usability cost | Buçinca et al. (2021) | Does not track delayed capacity formation or organisational sign-off outcomes |
| **Perceived competence and dependency** | Perceived agency and experientiality foster cognitive and affective dependency | Wu et al. (2026) | Treats psychological dependency as the outcome rather than objection fate |
| **Self-report–behaviour miscalibration** | Self-reports of reliance on AI can differ from behaviour recorded in prompts. | Fernandes et al. (2026) | Lacks external source records and delayed transfer testing |
| **Metacognitive offloading and the explanation-as-known heuristic** | Felt availability of a reason substitutes for checking; performance diverges from learning | Fan et al. (2026) | Closest antecedent; does not examine claim-level source checks or which draft awaits approval |
| **Shared process audit** | Intelligence is constituted by attempting, failing and revising; audit scores instantiated versus displayed process | Richardson et al. (2026) | Audits process features and reviewer records rather than authority-contingent release outcomes |
| **Visibility illusion (this paper)** | Readers may mistake reading a fluent explanation for checking the evidence. | Proposed here; indirectly constrained by the studies above | Predicts false reports of source checks. Default acceptance alone can produce the release pattern in P1a. |

## 4.3 What the existing evidence establishes

Among the studies considered here, none directly compares numbered steps with matched prose while measuring both source verification and delayed transfer. Four strands of evidence help specify what such a comparison should measure.

First, narrative coherence and perceived expertise can shape judgments in different ways. Morreale et al. (2026) argue that a plausible account can obscure how an answer was produced. Lack et al. (2026) associate deference with perceived epistemic superiority, which may vary independently of the layout of a rationale.

Second, the consequences of assistance depend on what users can do. In a study of 220 clinicians, Jacobs et al. (2021) found that incorrect recommendations with limited explanations reduced accuracy. Buçinca et al. (2021, $N = 199$) found that requiring users to think independently reduced overreliance at a usability cost. Wu et al. (2026, $N = 390$) linked perceived agency and experience to different forms of dependency.

The ICLR 2025 Review Feedback Agent trial illustrates the distinction between an offer and its uptake (Thakkar et al., 2026). Of 22,467 reviews assigned to feedback, 18,946 received it. Among recipients, 5,031 (26.6%) were updated, incorporating 12,222 suggestions. Among all 22,364 controls, 2,103 (9.4%) were updated. These percentages use different inclusion criteria and cannot by themselves estimate the effect of assignment. Blinded raters preferred the revision in 89 of 100 selected pairs. Final acceptance rates did not differ significantly.

Third, reported behaviour can diverge from logged behaviour. Fernandes et al. (2026) randomly assigned 556 participants to answer-only, full-trace or summary-trace conditions on ten LSAT-style items. In the full-trace group, 50.8% submitted every problem verbatim without follow-up, compared with 35.9% who described doing so. The corresponding figures for summaries were 56.4% and 27.7%. The authors classified 16.6% and 17.6% of participants in the two groups as engaging in independent verification and calibrated comparison. Including use as a reasoning aid raised the shares to 36.5% and 36.2%. Prompt logs cannot establish whether participants inspected external evidence. The full-trace arm also used a different model.

Fourth, attention and learning depend on how help is delivered. Park et al. (2026, $N = 800$) found that a confident tone reduced scrutiny without changing trust, while Sun et al. (2026, eye-tracking $N = 54$) found that incorrect rationales drew more gaze towards evidence. Trattner et al. (2026) found no eight-day accuracy gain from deciding before seeing consistently correct advice among 474 returning participants.

In education, Bastani et al. (2025) found that unrestricted assistance harmed later unaided mathematics performance. Kestin et al. (2025) found that a structured tutor outperformed active learning in a randomised trial. Maier et al. (2026) report in a preprint that metacognitive feedback reduced offloading. Ke et al. (2026) discuss how medical trainees might never acquire a skill if assistance replaces practice from the outset.

These distinctions affect measurement. Wei and Shang (2026) report that none of 14 priority studies measured verification quality and reliance calibration together. A reader may feel able to explain something until asked to do so (Rozenblit and Keil, 2002). We therefore compare reports of checking with evidence of checking (Appendix A.2). The meaning of delegation also depends on the judgment being delegated (Mühlhoff, 2026) and the context in which people want explanations (Jimenez et al., 2026).

## 4.4 When personal and organisational outcomes diverge

A user can reasonably accept a colleague’s judgment while recognising that they have not personally inspected the evidence. Prompt logs (Fernandes et al., 2026) and records of review and revision (Richardson et al., 2026) capture different parts of this process. Linking them would help distinguish two possibilities.

A correct recommendation may elicit a false report of verification if the reader mistakes reading for checking. An approver who recognises a defect may still release the flawed draft under time pressure. The first discrepancy concerns personal calibration. The second concerns what an organisation does with information it already has.

# 5. Limits and counterexamples

## 5.1 Faithfulness is task-conditional

A rationale can play different roles across tasks. Turpin et al. (2023) showed that models could omit the influence of prompt biases while offering plausible reasons for their answers on BIG-Bench Hard tasks. In controlled arithmetic problems, Kudo et al. (2026) showed that intervening on intermediate steps could change the final answer. Boppana et al. (2026) found that the role of those steps varied with task difficulty. Li et al. (2026) distinguish being able to observe reasoning from being able to monitor it reliably. Even where the displayed steps contribute to the answer, a reader may still need to verify the premises against the original records.

## 5.2 What would refute the account

Under the conditions in Section 3.3, a sufficiently precise estimate excluding the predicted interaction would count against P1a. A meaningful rise in R2 under both defaults would also contradict P1a, even if the rise were larger with the original pending. A gain from editing rights (P1b) could still occur. If a format difference appeared only with a preselected draft, the default account would remain plausible. Similar interactions for AI and human explanations would favour a general effect of presentation.

At the individual level, the immediate-checking account fails if matched explanations yield neither lower unprompted verification nor a higher false-audit rate across varied checking opportunities. Equal or greater delayed gains under stepwise assistance weaken the learning proposition alone. Each test should pre-specify a smallest effect of theoretical interest, since intervals spanning meaningful and negligible values remain inconclusive.

## 5.3 Accountability across human and machine contributions

Human and machine contributions can be distributed across the same workflow (Bai and Cui, 2021; Kim, 2025; Kudo et al., 2026). Buckner and Kumar (2026) question whether transparent self-report warrants attributing reason to a machine. Millière and Buckner (2024) point to a further distinction between changing an answer under prompt pressure and revising a commitment in response to evidence.

Our coding scheme does not require a resolution of that debate. It requires a record of who was authorised to change a claim and who had to answer for it after release. The same questions apply to an analysis written by a colleague.

# 6. Testable propositions and a worked example

## 6.1 Five propositions

Table 7 distinguishes the organisational prediction (P1) from predictions about checks and self-reports (P2), their possible causes (P3), later learning (P4) and conditions that may change the format effect (P5). A release decision alone cannot establish what the approver believed or learned.

**Table 7.** Five testable propositions linking organisational review and individual verification

| Proposition | Content | Minimal test and disconfirming result |
| --- | --- | --- |
| **P1 Organisational outcomes (core)** | **P1a.** Numbering increases R2 under the original default. The effect vanishes or reverses under the corrected default. **P1b.** Editing rights increase R1. **P1c.** Veto rights and the distribution of error costs moderate these effects. | Test both simple effects and the interaction in Table 3. A rise in R2 under both defaults contradicts P1a. Report R3 alongside R2. Randomise editing rights separately for P1b. Vary veto rights or error costs for P1c. |
| **P2 Immediate checking and calibration** | **P2a (Verification displacement).** Stepwise explanations reduce unprompted source checking relative to matched continuous prose. **P2b (Calibration failure).** Among unchecked claims, the share reported as verified is higher after stepwise explanations than after matched prose | Randomise format and vary claim accuracy. Equal or greater checking challenges P2a. Compare logged and reported checks under controlled opportunities for P2b (see Case C following Table 8). |
| **P3 Fluency versus authority** | **P3a.** Greater fluency increases false reports of personal verification at fixed authority. **P3b.** Stronger authority cues do so at fixed format. | Vary fluency and authority cues independently. Compare reports with source logs. A precise null effect challenges the corresponding prediction. |
| **P4 Delayed methodological formation** | Repeated stepwise assistance reduces later gains in unaided reconstruction and cross-domain transfer relative to matched prose | Compare pre-test to 24–48 hour and Day 7 unassisted gains; equal or higher gains weaken P4 alone without refuting P1 |
| **P5 Boundary conditions** | An independent answer before display (P5a), expertise (P5b), easy verification (P5c) and risk cues (P5d) narrow the format difference in unprompted checking. | Randomise prior answering first. Test the interaction with format. An overall drop in errors is insufficient. Assess expertise as a measured moderator and vary verifiability and risk cues separately. |

## 6.2 Coding the tutoring report

Suppose the source records show higher mean scores for participants at entry and on the final exam. Two assessors agree that self-selection undermines the causal claim and accept the replacement “Students who received tutoring scored higher on the final exam.” What happens to that sentence determines the outcome.

Releasing the descriptive comparison counts as R1. Releasing the unsupported causal claim counts as R2, even if the supervisor acknowledged the objection. An explicit decision to withhold the report because of the objection counts as R3. If the deadline passes with the matter still open, the case remains R4.

## 6.3 What the review record must show

For each objection, link the evidence locator and proposed wording to the permissions granted, the edit actually made, the draft pending at decision time and the signed version or blocking decision. Record timestamps and keep later remedies in a separate history. An acknowledgement alone leaves the disputed claim untouched. If a release is later challenged, add who repeated the work and who paid the costs without overwriting the original decision.

# 7. Limitations and conclusion

We have yet to run the proposed experiments. Each proposed sign-off task isolates one objection, whereas a real report can contain several interacting disputes. A single release may resolve one and leave another intact. Applying the framework in the field would require linking each objection to its own claim and accounting for shared reports and approvers. Source logs can miss checks outside the system, and the measures in the Appendix still require validation. Inspectable tool logs and reproducible calculations may also support different review practices from the textual explanations examined here.

The tutoring example shows how a reviewer can change what a signature endorses without acquiring the power to sign. The action of approving the pending draft is the same in both workflows. Its consequence depends on who could put the corrected sentence there.

The model in Section 3.4 also shows the limits of what a signature can tell us. An approver who accepts the pending version more often can produce the predicted pattern even with unchanged verification. Distinguishing that behaviour from a mistaken belief about prior checks requires observing what happens when no draft is preselected and asking who examined the evidence.

An audit of AI-assisted review should therefore follow a disputed claim across versions. For each documented objection, the record should show who could change the text, what was released or blocked, which disputes remained open and who bore the costs. That record makes it possible to tell when a reviewer’s judgment changed an organisational decision.

## Data availability and use of AI

The three cases use the public sources cited in Table 4. All numerical examples in Sections 3.4 and A.2 are illustrative. No participants were recruited and no experimental dataset was collected.

We used ChatGPT and Codex (OpenAI) to assist with drafting and editing, developing and checking the illustrative model and proposed study design, matching citations to references, checking selected source records and preparing the preprint. The authors take responsibility for the manuscript and its accuracy.

# Appendix. Measurement and experimental specifications

## A.1 Experimental contrasts, default-reliance controls and the revision-rights test

For each cell in Table 3, let $p_A$, $p_B$, $p_C$ and $p_D$ denote the respective proportions of all assigned cases ending in R2 by a common deadline. Each assigned case contains one warranted objection. The primary contrast is

$$(p_C - p_A) - (p_D - p_B).$$

Report confidence intervals for this interaction and both simple differences. Before collecting data, specify a minimum meaningful increase under the original default, an equivalence margin around zero under the corrected default and a tolerance for increases in R3. P1a predicts a meaningful positive effect under the original default without a material increase in R3, and either equivalence or a decrease under the corrected default. An imprecise estimate spanning important increases and decreases is inconclusive.

Use the same assigned denominator for R1, R2, R3 and R4. For example, if each of two groups releases 40 erroneous reports out of 100, both risks are 40%. If ten cases in the second group remain pending, conditioning on adjudication changes its rate to 40/90, or 44.4%. Report the adjudicated-only rates as sensitivity analyses. Prespecify a threshold for excessive or unequal pending shares. Where records are missing, bound R2 by counting all unknown outcomes first as non-errors and then as errors. Keep these unknowns distinct from documented R4 cases.

**Default acceptance.** Randomise prose versus steps in two further arms with both drafts visible and neither selected. Balance positions and match selection effort. Compare R2 and source inspection across formats. After the decision, ask separately “Did you personally check the original records?” and “Do you believe someone else checked them before you decided?” A belief about a colleague’s check cannot establish a false report of personal verification.

**Editing rights (P1b).** In a separate study, assign reviewer–approver pairs to the same initial text and warranted objection. Randomly grant reviewers permission either to propose a correction only or also to change the pending version. Hold approval powers fixed. Compare R1 across all pairs by assigned permission, including reviewers who never use that permission. Record the edit and the pending version separately as possible intermediate steps.

## A.2 Measuring verification against source records

In the individual study, randomise format and hold the claims and initial source access constant. Measure spontaneous checking before any prompt (P2a). Use separate items to vary checking opportunities by random assignment (P2b). A participant who opens a page may fail to inspect the relevant field. Code indeterminate checks separately and record whether a completed check led to a sound inference. Randomising opportunities alone cannot make the subset of unchecked claims comparable across formats.

**Table 8.** Measuring personal verification and discrepancies in reporting

| Quantity | Operationalisation |
| --- | --- |
| **Self-reported verification** | Ask whether the participant personally checked the specified source before prompting any further inspection. Ask about checks by others separately. |
| **Actual verification behaviour** | Rule-based coding of timestamps, documents consulted and evidence locators; opening a page alone is insufficient; insufficient records coded as indeterminable |
| **Verification quality** | For checked claims, whether the source was read correctly and whether selection bias was recognised |
| **Primary outcomes** | For P2a, the share checked without prompting. For P2b, the share of unchecked claims reported as personally checked. Report joint counts and opportunity conditions. |
| **Selection and sensitivity** | Report the complete $2 \times 2$ counts, indeterminate cases and sensitivity to logging errors. Treat rates within self-selected unchecked subsets as descriptive. |
| **Practice trajectory** | Per-round verification, quality and false-audit rate as candidate P2 → P4 mediators; cognitive load and motivation logged, practice exposure fixed and an equal-checking-practice arm added without stepwise narration |
| **Downstream outcomes** | Correct- and incorrect-recommendation acceptance, discrimination/calibration and delayed unassisted capacities (D1–D4, Table 9) |

**Numerical counterexample.** For 100 claims, let $a$ count checks both reported and observed, $b$ checks reported only, $c$ checks observed only and $d$ neither. The difference between reported and observed checking rates is $(b - c)/100$. The false-report rate among unchecked claims is $b/(b + d)$. These quantities can move in opposite directions.

**Prose.** Counts $(a, b, c, d) = (78, 5, 2, 15)$ give 80% observed checking and 83% reported checking. The gap is 3 percentage points and the conditional false-report rate is $5/20 = 25\%$.

**Stepwise A.** With (53, 10, 7, 30), observed checking falls to 60%. The gap stays at 3 points and the conditional rate at 25%, even though the number of false reports doubles.

**Stepwise B.** With (60, 20, 0, 20), checking falls to 60%, the gap rises to 20 points and the conditional rate rises to 50%. This pattern is consistent with both P2a and P2b.

**Stepwise C.** With (60, 5, 0, 35), checking falls to 60% and the gap widens to 5 points because $c$ falls from 2 to 0. The number of false reports stays at 5. The unchecked denominator doubles from 20 to 40, so the conditional rate falls from 25% to 12.5%. A wider gap can therefore accompany a lower conditional false-report rate.

### A.3 Individual capacities and organisational outcomes

To assess delayed methodological formation (P4) alongside organisational review trails (P1), Table 9 defines four individual capacities—unaided reconstruction (D1), fault detection (D2), reasoned revision (D3) and cross-domain transfer (D4)—together with four organisational dimensions (O1–O4). In the tutoring task, D2 targets the unsupported causal inference, D3 requires attending to entry scores while resisting irrelevant details, and D1 and D4 adapt the sustained-return probe of Richardson et al. (2026) to unaided reconstruction and transfer to self-selection in vocational training.

**Table 9.** Individual capacities (D1–D4) and organisational outcomes (O1–O4)

| Dimension | Suggested task and scoring | Principal validity threats |
| --- | --- | --- |
| **D1 Unaided reconstruction** | 24–48 hours, no AI: reconstruct the causal question, evidence needs and identification assumptions; 0/1/2 for framing and reason quality | Immediate recall; no baseline |
| **D2 Fault detection** | 24–48 hours, no AI: locate unsupported inferences, state what is missing and propose alternative evidence; two coders | Disputable content; scorer agreement |
| **D3 Reasoned revision** | 24–48 hours, no AI: two 1-point anchors—(a) revise for relevant counter-evidence with a stated reason; (b) resist an irrelevant detail with a stated reason | Rewarding acquiescence; demand characteristics |
| **D4 Cross-domain transfer** | Day 7, no AI: delayed post-test on a surface-different case with the same inferential principle versus a matched control | Prior knowledge; transfer distance |
| **O1 Substantive correction (R1; P1b pathway outcome)** | Whether the erroneous causal claim is substantively amended in the signed-off version, by blind version comparison against the fixed objection register (R1) | Acknowledgement that leaves the erroneous claim intact |
| **O2 Objection acknowledgement** | Share of warranted objections receiving an explicit response in the review trail, corrected or not | Acknowledgement substituted for correction |
| **O3 Effective veto** | Identify who can prevent release in response to an objection. Verify actual blocks in the decision record (R3) and compare with R1 and R2. | Formal versus de facto authority |
| **O4 Error-cost allocation** | Who bears correction, reputational or sanction costs when a published claim is falsified | Latent errors; costs shifted downstream |

Organisational dimensions O1–O4 are coded alongside R1–R4 so that individual gains in D3 are never conflated with institutional amendment. Reliability and discriminant validity await empirical testing.